\pdfoutput=1
\documentclass[letterpaper,twocolumn,10pt]{article}

\IfFileExists{usenix2019_v3.sty}{%
  \usepackage{usenix2019_v3}%
}{%
  \usepackage[letterpaper,textwidth=7in,textheight=9in,columnsep=0.33in,centering]{geometry}%
  \usepackage{mathptmx}%
  \usepackage[T1]{fontenc}%
}
\usepackage{microtype}
\usepackage{cite}
\usepackage{enumitem}
\usepackage{graphicx}
\usepackage{subcaption}
\usepackage{booktabs}
\usepackage{amsmath}
\usepackage{amssymb}
\usepackage{xspace}
\usepackage{xcolor}
\usepackage{pifont}
\usepackage{xurl}
\usepackage{hyperref}
\hypersetup{hidelinks}
\setlist{leftmargin=*,itemsep=2pt,topsep=3pt,parsep=0pt}
\makeatletter
\renewcommand\paragraph{\@startsection{paragraph}{4}{\z@}%
  {1.5ex \@plus 0.5ex \@minus .2ex}{-1em}{\normalfont\normalsize\bfseries}}
\makeatother

\newcommand{\name}{Encore\xspace}

\DeclareRobustCommand{\callout}[1]{\ding{\numexpr181+#1\relax}}%

\begin{document}
\raggedbottom  %

\date{}
\title{\Large \bf Inference State Shapes Future Execution:\\
  A Shared, Foreground-Aware Model Service for Personal Devices}
\author{{\rm Yilong Li\thanks{Email: {\tt yilong@cs.wisc.edu}} \quad Chengpo Yan \quad Suman Banerjee}\\
Department of Computer Sciences\\
University of Wisconsin--Madison}  %
\maketitle

\begin{abstract}
Foundation models are becoming a native capability of operating systems, shared
across applications. Each session accumulates tens to hundreds of megabytes of
inference state, which competes for memory with other sessions and with the
user's applications. On macOS and iOS, one short request from a second
application ended a session's reuse of its state and made its next request take
7--8$\times$ as long; on Android, the low-memory killer ended the model service
when an application loaded a model of its own.
Our key observation is that
retaining a session's state avoids the prefill of its history and the encoding
of its images on its next request, and that a request without these stages can
run on a slower processor that disturbs the foreground less. We present \name, a shared model service that values each state by the time it would save
and the contention with the foreground it would avoid, and uses this value to decide which states to retain, which to prefetch,
and where each request runs. On a Mac Studio and an AMD Ryzen AI PC, given the same memory
and storage, \name resumes waiting sessions up to 2.8$\times$ faster than existing
state-retention policies and cuts the foreground's jank rate by up to 91\%; on a Galaxy~S25 it is
4.1--4.3$\times$ faster, though the phone's foreground still misses most of its
deadlines.
\end{abstract}

\vspace{-0.6em}
\section{Introduction}
\label{sec:intro}
\vspace{-0.4em}

Foundation models are emerging as a native capability of modern operating
systems. Microsoft exposes Phi Silica through Windows AI APIs, Apple provides
access to its on-device model through the Foundation Models framework, and
Android integrates Gemini Nano through
AICore~\cite{microsoft2026phisilica,apple2026foundationmodels,google2026gemininano}.
These interfaces allow applications to invoke a shared system model without
deploying and managing weights of their own. The models run on personal
devices: phones, PCs, and edge devices. On each, the model shares the device
with a \emph{foreground} application, the one the user is interacting with or,
on a device without a screen, the task that has to meet a deadline. Applications increasingly hold long-lived, stateful sessions with these
models, not isolated requests.

\begin{figure}[t]
  \centering
  \includegraphics[width=0.9\columnwidth]{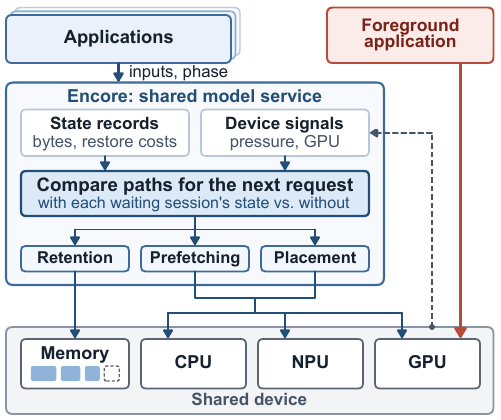}
  \vspace{-0.5em}
  \caption{Overview of \name. While sessions wait, \name compares each session's
  next request with and without its state and decides which states to retain and
  which to prefetch; when a request arrives, the same predictions choose its path.}
  \label{fig:overview}
  \vspace{-1.0em}
\end{figure}

\begin{figure*}[t]
  \centering
  \begin{subfigure}[t]{2.12in}
    \centering
    \includegraphics[width=2.12in]{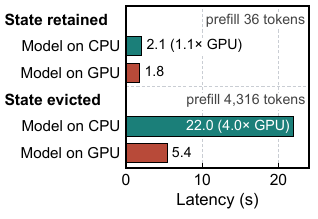}
    \caption{End-to-end latency}
    \label{fig:paths:latency}
  \end{subfigure}\hfill
  \begin{subfigure}[t]{1.14in}
    \centering
    \includegraphics[width=1.14in]{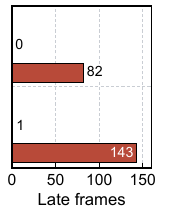}
    \caption{Late frames}
    \label{fig:paths:late}
  \end{subfigure}\hfill
  \begin{subfigure}[t]{3.0in}
    \centering
    \includegraphics[width=3.0in]{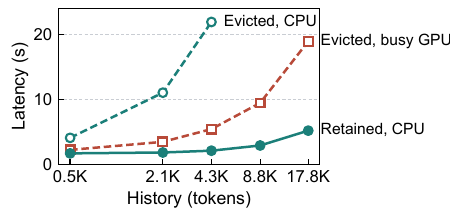}
    \caption{Latency by history length, GPU busy}
    \label{fig:history}
  \end{subfigure}
  \vspace{-0.5em}
  \caption{With its state retained, a session's next request runs on the CPU
  almost as fast as on the GPU and, unlike on the GPU, leaves the foreground's
  frames on time; with the state evicted, the request takes ten times as long on
  the CPU, and on the GPU 143 frames are late (Qwen3.5-4B on a Mac Studio, a
  64-token answer, medians of three runs). The foreground is a 60\,fps rendering
  loop; a frame is late when it misses its 16.7\,ms deadline. (c)~The gap grows
  with the length of the history.}
  \label{fig:paths}
  \vspace{-1.0em}
\end{figure*}

Sharing a single copy of the weights, however, solves only part of the resource
problem. Each session can also accumulate tens to hundreds of megabytes of
inference state, which persists while the session waits for tool results or
user input~\cite{chang2026agentic}. If the state is retained, the session's
next request extends it with a short prefill and a decode. If it is evicted,
the request must first recompute the session's entire history and re-encode its
images. A personal device can run the model on its CPU, GPU, and often an NPU,
but this recomputation is expensive, and the backend that finishes it soonest
is often one that competes with the foreground application.

Retaining a state consumes memory, which on a phone or a PC is fixed, shared
with the user's applications, and reclaimed by the operating system whenever
they need it. Evicting it defers a cost in computation that is paid later, and
not necessarily by the application that caused it. Shipping model services can
lose a session's reusable state after another application's request or under
memory pressure (\S\ref{sec:motivation}).

Our key observation is that retaining a state changes where the next request
can run, and not only how much it must compute. Without the recomputation, the
request finishes in acceptable time on a slower processor that disturbs the
foreground less. We call the stages that a request must still run, together
with the backends that run them, its \emph{execution path}. A path \emph{spares
the foreground} if none of its stages runs on a backend that contends with the
foreground application. In Figure~\ref{fig:paths}, a request on such a path
completes in 2.1\,s with its state and in 22\,s without it, but the path
matters only while the foreground holds the GPU.

The value of a state therefore depends on the load of the device when the
session resumes and on how the device couples its processors. On a Mac Studio, recomputing a state on
the CPU leaves a foreground on the GPU undisturbed; on an AMD Ryzen AI PC, whose CPU and GPU share a power budget, it disturbs that foreground more
than recomputing on the GPU itself (\S\ref{sec:motivation}).
Because concurrent sessions share a memory budget, serving one request can
evict another session's state and thereby change the execution path that
session must take, after the first request has already finished. Managing
inference state is managing future execution.

No existing layer makes this decision. An application's agent harness holds no inference state and observes
only its own task, and the operating system pages the service's memory without
knowing which session a page belongs to or what it would cost to recompute. Systems that manage KV state compress it, evict it by
recency or expected reuse, or keep it in
storage~\cite{yin2024llms,yin2026libra,wang2026npugen,abhyankar2024infercept,li2026continnum,miao2026park},
and systems that divide a model among a device's processors place a request
given the states that exist~\cite{li2026crossinfer}. None decides which states
to retain so that later computation runs where it disturbs the foreground least
(\S\ref{sec:related}). The decision belongs to the model
service, which already holds the states and observes both the waiting sessions
and the device's load. Inference state should be managed as a system resource,
much as Windows manages video memory across
applications~\cite{schechter2006wddm,microsoft2025wddm}.

We present \name, a shared model service built on this principle
(Figure~\ref{fig:overview}). For each waiting session, \name estimates what the
session's next request would gain from its state under the expected load: the
time saved and the contention with the foreground avoided. This gain is the
state's value. With it, \name decides which states to retain within the memory budget and which evicted states to
\emph{prefetch} before their sessions return, and it places each request by the same measure. We implement \name and evaluate
it on a Mac Studio with an M4 Max, a PC with an AMD Ryzen AI Max+ 388, and a
Galaxy~S25 phone, whose processors are coupled differently. When memory and storage cannot hold every state, \name resumes
waiting sessions 2.1--2.8$\times$ faster than existing state-retention policies
on the Mac Studio, 1.6--1.7$\times$ on the AMD PC, and 4.1--4.3$\times$ on the
Galaxy~S25, and it lowers the foreground's jank rate by 74--91\% on the two PCs
(\S\ref{sec:eval}).

This paper makes the following contributions:
\begin{itemize}
\item We measure, on shipping systems and on three devices, how retaining or
  evicting a session's state changes what its next request must compute and
  where it can run, and how one application's request can slow another's later
  (\S\ref{sec:motivation}).
\item We define a state's value from the predicted latency of its session's
  next request and that request's contention with the foreground, and use this
  one value for retention, prefetching, and placement (\S\ref{sec:design}).
\item We build \name, a shared on-device model service, and evaluate it on a
  Mac Studio, an AMD Ryzen AI PC, and a Galaxy~S25 (\S\ref{sec:impl}, \S\ref{sec:eval}).
\end{itemize}
\vspace{-0.6em}
\section{Motivation}
\label{sec:motivation}
\vspace{-0.4em}

A finished request can still interfere with another application. We observe this
on shipping operating systems (\S\ref{sec:motivation:services},
\S\ref{sec:motivation:interference}), measure its cost when the model shares
processors with other applications (\S\ref{sec:motivation:demand}), and argue
that only the model service can manage it (\S\ref{sec:motivation:who}).

\vspace{-0.5em}
\subsection{Foundation Models as System Services}
\label{sec:motivation:services}
\vspace{-0.3em}

\begin{table}[t]
\centering
\footnotesize
\setlength{\tabcolsep}{3pt}
\begin{tabular}{@{}lrrr@{}}
\toprule
 & Mac Studio & iPhone 15 Pro & Galaxy S25\footnotemark[1] \\
\midrule
\multicolumn{4}{@{}l}{\emph{A, long session: its next request (s)}} \\
\quad with its state & 0.22 & 0.30 & 0.23 \\
\quad without its state & 1.72 & 1.99 & 0.54 \\
\quad after B ran once & 1.75 & 2.11 & 0.23 \\
\quad state kept after B & no & no & yes \\
\addlinespace
\multicolumn{4}{@{}l}{\emph{B, short request: time to first token (s)}} \\
\quad alone & 0.28 & 0.64 & 0.22 \\
\quad queued behind A & 3.67 & 5.19 & 0.80 \\
\quad slowdown & 13.2$\times$ & 8.0$\times$ & 3.7$\times$ \\
\addlinespace
\multicolumn{4}{@{}l}{\emph{Policy}} \\
\quad background requests & served & suspended & refused \\
\bottomrule
\end{tabular}
\caption{Two applications~(A, B) share each system's on-device model. A returns
  to a long session (2.5K--2.9K tokens of history); B sends a single short
  request (50--90 tokens). On Apple's systems, that one request is enough to cost
  A its state, and on all three, B queues behind A.}
\label{tab:shipping}
  \vspace{-1.0em}
\end{table}

Apple, Google, and Microsoft ship their on-device models as parts of the
operating system, shared across applications. Windows installs and updates Phi
Silica with the system~\cite{microsoft2026aicomponents} and runs it on the NPU
of a Copilot+ PC or on the GPU of a PC without
one~\cite{microsoft2026phisilicatn}, so the system chooses
which processor runs the model. We measure Apple's Foundation
Models~\cite{apple2026foundationmodels} on a Mac Studio and an iPhone~15~Pro,
and Android's AICore with Gemini Nano~\cite{google2026gemininano} on a
Galaxy~S25. On each device, two applications of our own share the model
through its public API. Application A holds a session whose history is 2.5K to
2.9K tokens, application B issues short requests of 50 to 90 tokens, and a
60\,fps rendering loop stands in for a foreground application that does not
use the model (Table~\ref{tab:shipping}).\footnotemark[1]%
\footnotetext[1]{On the Galaxy~S25 we time each request to its first token, with
A's history declared as a prefix unless noted (the form AICore retains). On
Apple's systems, Xcode's Foundation Models instrument reports each request's
processing time and how many of its input tokens were served from the KV
cache.}\setcounter{footnote}{1}

All three systems run the model on a dedicated NPU, Apple's Neural Engine or
Qualcomm's Hexagon, and the rendering loop loses no more frames during a long prefill than it does alone. All three serve one request at a time, in arrival order.
They differ in what an application outside the foreground may do. Android
refuses its requests. Once A left the foreground on the Galaxy~S25, the system rejected
every one of its 124 requests, and it served A again the moment A
returned~\cite{google2026mlkitgenai}. iOS suspends a background application
unless it holds a background task, and macOS lets background applications run
without limit.

\vspace{-0.5em}
\subsection{Interference Beyond Execution}
\label{sec:motivation:interference}
\vspace{-0.3em}

\noindent\textbf{A state lost to another application's request.}
When no other application used the model, A reused its state. On the Mac, 99\%
of the input tokens of its next request came from its retained state, and the
model ran for 0.22\,s. B then issued one 50-token request, which took 0.14\,s. None of the 2,599 input
tokens of A's next request came from its state, and the model ran for 1.75\,s,
as long as for a session that never had a state and 7.9$\times$ as long as
before. The iPhone behaved the same way (7.0$\times$). A and B never ran
together, so contention does not explain the loss. Idleness does not
explain it on the Mac either: with no request from B,
2,493 of A's 2,516 tokens still came from its state after 30\,s of idle time
under a heavy GPU load. On the iPhone, an idle state did not last 10\,s.

\noindent\textbf{Declared prefixes on Android.}
On the Galaxy~S25 the service retains the state of a declared prefix, and the
next request starts in 0.23--0.29\,s instead of 0.54\,s. Unlike Apple's, this
state survived another application's request and ten minutes in the background;
with 5\,GB free, the service never had to evict
(\S\ref{sec:motivation:who}).

\noindent\textbf{Queueing behind another request.}
None of the three systems preempts a running request. A, in the background and
without its state, began recomputing its history, and B's 50-token request
arrived 150\,ms later. On the Galaxy~S25, where a background application's
requests are refused (\S\ref{sec:motivation:services}), A and B shared a split
screen, and A declared no prefix. B waited for A's whole reply. On the Mac
it reached its first token after 3.67\,s instead of 0.28\,s (13.2$\times$), and
on the iPhone and the Galaxy~S25 its first token took 8.0$\times$ and
3.7$\times$ as long as when B ran alone (Table~\ref{tab:shipping}). A scheduler that let B preempt A would remove B's
wait, but not A's recomputation, which exists because an earlier request
discarded A's state.

\vspace{-0.5em}
\subsection{Inference State and Processor Demand}
\label{sec:motivation:demand}
\vspace{-0.3em}

\begin{figure}[t]
  \centering
  \includegraphics[width=3.33in]{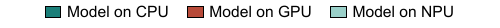}\\[1pt]
  \begin{subfigure}[t]{1.32in}
    \centering
    \includegraphics[width=1.32in]{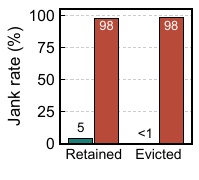}
    \caption{Mac Studio}
    \label{fig:coupling:mac}
  \end{subfigure}\hfill
  \begin{subfigure}[t]{1.04in}
    \centering
    \includegraphics[width=1.04in]{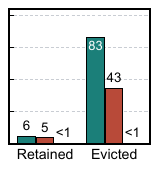}
    \caption{AMD PC}
    \label{fig:coupling:amd}
  \end{subfigure}\hfill
  \begin{subfigure}[t]{0.95in}
    \centering
    \includegraphics[width=0.95in]{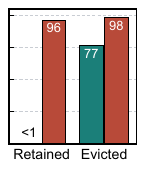}
    \caption{Galaxy S25}
    \label{fig:coupling:s25}
  \end{subfigure}
  \vspace{-0.5em}
  \caption{Which processor spares a foreground on the GPU differs by device.
  Bars give the foreground's jank rate while a session's next request runs on
  each processor, with its state retained or evicted (three runs each).
  (a)~The request of Figure~\ref{fig:paths}. (b)~Qwen3.5-4B, a 4.3K-token
  history, a 60\,fps loop that uses 86\% of each frame. (c)~Qwen2.5-VL-3B, a
  1.8K-token history, a 60\,fps OpenCL loop.}
  \label{fig:coupling}
  \vspace{-1.0em}
\end{figure}

The built-in models above run on a dedicated NPU, but a shared service cannot
count on one: Phi Silica already runs on the GPU of a PC that has no NPU
(\S\ref{sec:motivation:services}), and where there is an NPU, the GPU can still
be the faster processor. On the same Mac Studio, Qwen3.5-4B on our prototype's
backends prefills fastest on the GPU, its image encoder runs there too,
and a session's state takes 70--636\,MB for histories of 0.5K--17.8K tokens.

\noindent\textbf{One request, with and without its state.}
Figure~\ref{fig:paths} shows one history of 4.3K tokens, and the gap between its
paths grows with the history (Figure~\ref{fig:history}). While a foreground
application holds the GPU, a request with its state completes on the CPU in
1.7--2.1\,s for histories up to 4.3K tokens and in 5.2\,s at 17.8K, where
recomputing on the busy GPU takes 19\,s. A session with images must also encode
them again once its state is evicted.

\noindent\textbf{The same request on other devices.}
Which processor spares the foreground differs by device
(Figure~\ref{fig:coupling}). On the AMD PC (Ryzen AI Max+ 388, Radeon 8060S) the
CPU and the GPU share one 70\,W power budget, and recomputing a state on the
CPU takes power from the GPU. The GPU's clock falls from 2.2 to 1.5\,GHz, and
the foreground's jank rate reaches 83\%, about twice what recomputing on the
GPU itself causes. Unlike on the Mac Studio, the CPU is thus the processor that
disturbs the foreground most, whereas recomputing on the NPU keeps the jank
rate under 1\%. On
the Galaxy S25 (Snapdragon 8 Elite) the coupling is thermal: a recomputation on
the CPU takes 91\,s and heats the phone until the GPU is throttled, and the
foreground's frames keep missing their deadline for 10 to 30\,s after it ends.
Of the CPU and GPU configurations in Figure~\ref{fig:coupling:s25}, only a
request that continues from its state on the CPU keeps the jank rate under
1\% (\S\ref{sec:eval:s25} adds the NPU).

Which processor spares the foreground also depends on the foreground. When it
is a build on the Mac Studio's CPU, a request on the GPU lengthens the build by
2\% and runs as fast as on an idle device; on the CPU it lengthens the build by
8--10\%. On the AMD PC the GPU is the worst choice for a build, lengthening it
by 89--95\%, because the GPU's power draw lowers the cores' clocks.

\vspace{-0.5em}
\subsection{The Limits of Application- and OS-Level Management}
\label{sec:motivation:who}
\vspace{-0.3em}

An application, or the agent harness that runs its tasks, cannot control whether
its inference state stays in memory. It can rebuild a lost state from its input
history, but only by recomputing it, and it sees neither the device's load nor
other applications' sessions. Bringing its own model adds to the contention:
side by side on the Galaxy~S25, an application's 4B model took 1.6$\times$ as
long and the system's model 2.0$\times$. The operating system's memory
management, for its part, does not know what recovering a state costs. When
that application loaded its model, the low-memory killer ended 59 processes
within two seconds, the model service among them; per-process accounting showed
the service at 204\,MB, while its model occupied 1.0--1.3\,GB in buffers the
accounting does not count. The model service holds every session's state, knows
from applications which sessions are waiting, and reads the device's load, so
it is the layer that can manage state across applications.
\vspace{-0.6em}
\section{Inference State as a System Resource}
\label{sec:resource}
\vspace{-0.4em}

Before \name can decide which states to retain, it needs to know what a state is
and what losing one would cost. This section defines a session's inference
state and when it can be reused (\S\ref{sec:resource:state}), and then the forms
in which \name holds a state and the record it keeps for the decisions of
\S\ref{sec:design} (\S\ref{sec:resource:paths}).

\vspace{-0.5em}
\subsection{Sessions, Requests, and Inference State}
\label{sec:resource:state}
\vspace{-0.3em}

An application creates a session and accesses it through a session handle.
\name accounts for memory and controls access per session, and it schedules
requests: each request belongs to one session and has an input that is fixed
when the request starts. A request runs on a backend, the runtime that executes
the model on one processor or on a combination of processors. When the request
finishes, the backend holds the session's inference state for the input up to
some position, in that backend's format: the KV cache and, for hybrid models
such as Qwen3.5, the recurrent state. The application controls the session's
input. It may append to the input or replace an earlier part, and \name does
not modify it. A state can be reused only by the model that computed it, for an
input that begins with exactly the sequence the state covers, and on the
backend that produced it or one with a compatible format. Reuse must also start
at a position the backend can restore. A model with recurrent state cannot be
rolled back, so reusing a shorter prefix requires a checkpoint taken at that
position. Each session is in one of four phases (ready, waiting on a tool,
waiting on the user, or ended), which the application declares or the service
infers from the session's activity; the phase indicates how soon the state will
be needed.

\vspace{-0.5em}
\subsection{State Forms and Records}
\label{sec:resource:paths}
\label{sec:resource:record}
\vspace{-0.3em}

\begin{table}[t]
\centering
\footnotesize
\setlength{\tabcolsep}{3pt}
\begin{tabular}{@{}p{0.85in}p{0.72in}p{1.6in}@{}}
\toprule
Form of the state & Memory used & Stages of the next request \\
\midrule
In memory & full state & \raggedright prefill of new input, decode \tabularnewline
Swapped out & none & \raggedright swap-in, prefill of new input, decode \tabularnewline
Image embeddings & 1.5\,MB/image & \raggedright prefill of history and new input, decode \tabularnewline
Evicted & none & \raggedright image encoding, prefill of history and new input, decode \tabularnewline
\bottomrule
\end{tabular}
\caption{Stages of a session's next request, by the form in which its state is
  held.}
\label{tab:representations}
  \vspace{-1.0em}
\end{table}

Unlike a memory page, which can be restored only from a saved copy, a state can
also be recomputed from the session's input. \name holds a session's state in
one of four forms, and each fixes the stages of the session's next request
(Table~\ref{tab:representations}). A state in memory can also be imported into
another backend~\cite{li2026crossinfer}, but only between backends validated as
compatible, because backends differ in their arithmetic. A swap-in takes
15--26\,ms for 92--161\,MB on the Mac Studio. \name never reads, compresses, or
truncates a state. It keeps a record for each one: the input span the state
covers, its model, form, and measured size, the backends that can continue it,
the session and application it belongs to, and the measured cost of each way of
restoring it, by input length and load, which \S\ref{sec:design} uses to value
the state. Memory accounting includes the transient peak of a swap-in or an
import and each backend's copy of the model's weights. \name takes a path only
if it can first reserve the memory the path needs at its peak, and one budget
covers the states of all sessions and models on the device. Budgets, residency,
and placement never enter a model's input: an application observes whether its
request was admitted, queued, or deferred, and decides what to tell its model.
\vspace{-0.6em}
\section{Choosing Future Execution Paths}
\label{sec:design}
\vspace{-0.4em}

\begin{figure}[t]
  \centering
  \includegraphics[width=\columnwidth]{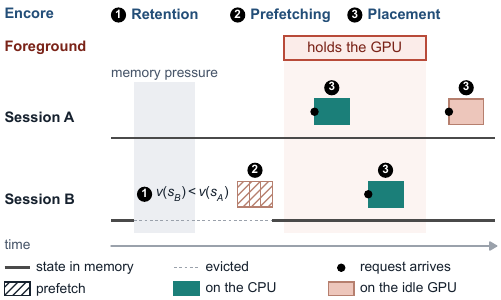}
  \vspace{-0.5em}
  \caption{The three decisions for two sessions over one foreground episode
  (schematic). Under memory pressure, retention (\callout{1}) evicts the state
  worth less. Prefetching (\callout{2}) recomputes it on the GPU while the GPU
  is idle and its session still waits. Placement (\callout{3}) runs requests
  from their states on the CPU while the foreground holds the GPU, and on the
  GPU after it leaves.}
  \label{fig:decisions}
  \vspace{-1.0em}
\end{figure}

\name uses one cost model for its three decisions. The model accounts for a
request's predicted latency and its contention with the foreground
(\S\ref{sec:design:worth}, \S\ref{sec:design:predict}). \emph{Retention}
chooses which states stay in memory, \emph{prefetching} chooses which evicted
states to bring back before their sessions return, and \emph{placement} chooses
the path of an arriving request (Figure~\ref{fig:decisions}).

\vspace{-0.5em}
\subsection{Valuing a Waiting Session's State}
\label{sec:design:worth}
\vspace{-0.3em}

Let the load $\ell$ be the set of processors that the foreground application is
using. With the state $s$, a session's next request can take any execution path
that starts from $s$; without it, the request has the paths that start from
what the service still holds for the session
(Table~\ref{tab:representations}). A path contends under $\ell$ if one of its
stages runs on a backend that contends with the foreground for a processor in
$\ell$ (\S\ref{sec:design:predict}); otherwise it spares the foreground.

Each path has a cost in seconds, its predicted completion time $T_\ell$ plus
the bound $B$ if the path contends:
\[
  C_\ell(\text{path}) = T_\ell(\text{path}) + B \cdot [\text{path contends under } \ell].
\]
The bound is a configured value, not a measured time: the largest additional
latency that \name accepts for a request in order to spare the foreground. For a waiting session, $T_\ell$ excludes the
wait for a backend that another session occupies, which is known only at
placement (\S\ref{sec:design:run}). A request takes its path of least cost.
Let $C_\ell(\text{with } s)$ and $C_\ell(\text{without } s)$ be the least costs
with and without the state. The value of $s$ under load $\ell$ is
\[
  \Delta_\ell(s) = C_\ell(\text{without } s) - C_\ell(\text{with } s).
\]
This value is the time the state saves, plus $B$ if the request's least-cost
path contends without the state and spares the foreground with it.

Consider the request of Figure~\ref{fig:paths} with $B = 6$\,s, the value on
the two PCs. With the GPU idle, no path contends, the request runs on the
GPU either way, and the state saves 2.9\,s. When the foreground holds the GPU,
the request with its state runs on the CPU in 2.1\,s. Without the state, the
CPU path takes 22\,s and the busy GPU 5.4\,s, at a cost of 11.4\,s, so the
request takes the GPU. The state is then worth 9.3\,s: the 3.3\,s it saves plus
the bound of 6\,s. With $B$ above 16.6\,s, the request without its state would
stay on the CPU, and the state would be worth 19.9\,s.

The request has not arrived yet, so \name takes the expectation over the load
at its arrival and over whether it arrives before an evicted state could be
prefetched:
\[
  v(s) = p(s) \sum_{\ell} \pi_\ell \, \Delta_\ell(s),
\]
where $\pi_\ell$ is the share of recent time the device spent under load $\ell$
and $p(s)$ is the probability that the session returns before \name could
prefetch $s$. If the session returns later, \name has time to prefetch $s$
(\S\ref{sec:design:prepare}).

\vspace{-0.5em}
\subsection{Predicting Execution Paths and Their Costs}
\label{sec:design:predict}
\vspace{-0.3em}

\noindent\textbf{Paths.}
An execution path assigns each stage of a request to a backend. The form of the
state fixes the stages (Table~\ref{tab:representations}), and the state's
record gives the backends that can continue it and the memory the path must
reserve (\S\ref{sec:resource:record}).

\noindent\textbf{Time.}
\name predicts a path's completion time as $T = W + P + S$: the wait $W$ for
the path's backends, the time $P$ to restore the state by a swap-in, an import,
or a recomputation, and the time $S$ to prefill the new input and decode the
answer. It estimates each term from the requests it has run, per backend and
input length, and separately for each load, because a backend that shares a
processor or a power budget with the foreground runs slower while the
foreground is active. A calibration of each backend, alone and under a
foreground load, supplies the estimates before any request has run. The length
of an answer is estimated from the session's recent answers.

\noindent\textbf{Contention with the foreground.}
Whether a backend contends with the foreground depends on how the device
couples its processors (\S\ref{sec:motivation:demand}). \name takes this as a
declared property of the device: for each backend, the processors whose use by
another application contends with it. On the Mac Studio, the GPU backend and
the image encoder on the GPU contend with a foreground on the GPU; the CPU
backend, the NPU backend, and the encoder on the Neural Engine do not. On the
AMD PC the CPU backend contends with it as well. Everything else about a
device, \name measures.

\noindent\textbf{Load and return-time prediction.}
\name estimates $\pi_\ell$ from the operating system's counters of GPU use by
other processes, as each load's share of the last ten minutes. To estimate
$p(s)$, \name looks at the session's earlier waits in the same phase (on a tool
or on the user) that lasted at least as long as the current one already has.
The estimate is the fraction of those that ended within the further time a
prefetch of $s$ would take.

\vspace{-0.5em}
\subsection{Retention}
\label{sec:design:keep}
\vspace{-0.3em}

\name evicts states when the operating system reports memory pressure or when
a finished request's state does not fit within the memory budget. It never
evicts a state that a running request is using, and it first evicts the states
of sessions that their applications have declared finished. Among the rest, the set $\mathcal{S}$,
it evicts the subset that frees the required memory $M$ at the least total
value:
\[
  E^{*} = \arg\min_{E \subseteq \mathcal{S}} \sum_{s \in E} v(s)
  \quad \text{s.t.} \quad \sum_{s \in E} m(s) \ge M,
\]
where $m(s)$ is the size of $s$. States range from tens to hundreds of
megabytes, so ranking them by $v$ alone would not do. A personal device holds
few sessions: with at most 16 states in $\mathcal{S}$, \name tries every subset, and
beyond that it solves a knapsack over $M$ in 1{,}024 steps. The $v$ of a state is computed against what the
service would still hold for the session afterwards, a copy in storage or its
image embeddings (Table~\ref{tab:representations}). A copy in storage counts
only if storage can hold it without displacing a more valuable copy. Otherwise
the state is valued as if it had no copy, since counting on a copy that storage
will not keep would make two sessions' states evict each other in turn.

\name swaps an evicted state out to storage while the storage budget allows,
and a swapped-out state keeps its paths, each preceded by a swap-in. When
storage is full, \name first removes the copies whose sessions lose the least by
recomputing. When it recomputes a state, it reuses the image embeddings it
still holds for the session and re-encodes only the images whose embeddings are
missing.

\vspace{-0.5em}
\subsection{Prefetching}
\label{sec:design:prepare}
\vspace{-0.3em}

While a session waits, \name can bring its evicted state back by swapping it
in, or by recomputing it from the session's input on a backend that does not
contend with the foreground. It considers a state for prefetching when the
state is not in memory and the session's input is known, values it by the $v$
it will have once restored, and prefetches one state at a time. A prefetch may
take memory from other sessions' states, and it occupies a backend that a
request may need. \name therefore admits it only if the restored state is worth
more than the states it displaces plus the delay it is expected to impose on
requests waiting for its backend.

A prefetch must be easy to stop, because neither requests nor the foreground
announce their arrival. \name recomputes a state in chunks of 128 to 512
tokens, depending on the backend. At each chunk boundary it stops if the
foreground has started to use a processor that the backend contends with, or if
an arriving request gains more from the backend than the rest of the prefetch
is worth. If a session returns while its state is being prefetched, its request
waits for the prefetch when that is faster than starting without the state.

\vspace{-0.5em}
\subsection{Placement}
\label{sec:design:run}
\vspace{-0.3em}

When a request arrives, \name predicts its paths from what the service still
holds for the session and the load at that moment
(\S\ref{sec:design:predict}), and the request takes the path of least cost
(\S\ref{sec:design:worth}), where $T_\ell$ now includes the wait for a backend
that another session occupies. The request thus takes a path that spares the
foreground unless a contending path would finish more than $B$ sooner; with no
foreground active, or no path that spares it, it takes the fastest path.
Requests whose paths share no processor run concurrently. The NPU backend also
uses the CPU on the PCs (\S\ref{sec:impl}), so it occupies both. \name revisits the choice at the chunk boundaries of a long
prefill, under the load of that moment. Because moving discards the prefill
done so far, a request moves only when starting over on another path costs less
than continuing, as when the foreground leaves the GPU during a recomputation
on the CPU.

\vspace{-0.6em}
\section{Implementation}
\label{sec:impl}
\vspace{-0.4em}

\name runs as a user-level system service and changes neither the kernel nor
the model. It has three parts. The service (16K lines of C++) keeps the
sessions, their requests, and a record of what each request cost in an SQLite
database. It makes the retention and prefetching decisions of
\S\ref{sec:design} in a planning pass once a second, and it chooses a request's
path when the request arrives, without waiting for a pass. A
worker (4.7K lines of Python) runs requests on the device's backends and holds
the states; between planning passes it enforces the memory and storage budgets
itself, evicting by the values of the service's last pass. Applications open sessions and submit requests through a 1K-line
SDK; they and the worker reach the service over a Unix-domain socket.

\noindent\textbf{Backends.}
The worker runs requests through CrossInfer~\cite{li2026crossinfer}, which keeps
a session's history separate from each engine's KV state, so that a state built
on one processor can continue on another; it provides the CPU and GPU backends
and the image encoder. For \name we added an NPU backend on each PC, which
runs the model's projections on the NPU (the Neural Engine on the Mac Studio,
the XDNA~2 on the AMD PC) and the rest of the graph on the CPU. We also added
the operations that managing state requires: swapping a state out to storage
and back in, stopping a recomputation at a chunk boundary, encoding a session's
images on the Neural Engine while the GPU is held, and keeping a session's image
embeddings in memory, counted against the budget for states.

\noindent\textbf{Signals.}
On macOS the service reads, once a second, the GPU time of every process other
than \name's; on Linux, the GPU driver's per-client busy time. It measures CPU
load as the number of cores that other processes keep busy at once. Memory
pressure comes from the operating system; on the AMD PC, from the kernel's
pressure-stall information.

\noindent\textbf{Use of coding agents.}
The ideas and the design of \name are the authors'. We used Claude Code and
Codex to implement the system and to polish the text of this paper, and also to
build the experiment pipeline and to refine the figures.
\vspace{-0.6em}
\section{Evaluation}
\label{sec:eval}
\vspace{-0.4em}

We evaluate whether \name lets waiting sessions resume sooner and lowers the
foreground's jank rate, given the same memory: against existing retention
policies on the Mac Studio (\S\ref{sec:eval:choice}), with the sources of its
gain (\S\ref{sec:eval:valuation}), and then on the AMD PC
(\S\ref{sec:eval:amd}) and the Galaxy~S25 (\S\ref{sec:eval:s25}).

\vspace{-0.5em}
\subsection{Setup}
\label{sec:eval:setup}
\vspace{-0.3em}

\noindent\textbf{Platforms.}
We evaluate on the Mac Studio (M4 Max, 64\,GB) and the AMD PC (Ryzen AI Max+
388, Radeon 8060S, 32\,GB). Each gives \name a CPU, a GPU, and an NPU backend
(\S\ref{sec:impl}), and both run Qwen3.5-4B with 4-bit weights. On the Mac Studio the CPU and GPU backends map one copy of the weights; on the
AMD PC the NPU backend holds a second copy. On the Mac Studio the NPU
backend prefills twice as fast as the CPU backend, 2.3K tokens in 4.9\,s against
9.6\,s, and a foreground on the GPU loses no frames while it runs.

\noindent\textbf{Workload.}
Six sessions share the model. Three analyze logs of 1K--3K tokens, one is an
assistant, and two read charts, with four and eight images. Together they take
24 requests, and between requests a session waits on a tool or on its user for a time
drawn from the interception times that InferCept
reports~\cite{abhyankar2024infercept}. The foreground is a 60\,fps rendering
loop on the GPU that fills 86\% of each 16.7\,ms frame and starts and stops on
a schedule of its own; a foreground on the CPU is measured only path by path
(\S\ref{sec:motivation:demand}). We report a request's \emph{end-to-end latency}, from its arrival at the end
of its session's wait to its last token, and the foreground's \emph{jank
rate}, the share of its frames that miss their 16.7\,ms
deadline~\cite{xin2026sereno}.

\noindent\textbf{Policies.}
Without storage, we compare \name with three retention policies:
InferCept's~\cite{abhyankar2024infercept}, recency, and Continuum's time-to-live
(TTL)~\cite{li2026continnum}. With storage, we compare it with a tiered LRU,
which swaps states out to storage and evicts the least recently used state from
memory and from storage. Each baseline is a retention policy: it decides which
states to retain, and its requests run on the GPU backend.
For InferCept we run the authors' scheduling code, refitted
to each device; on the Mac Studio it is also given the true duration of every
wait, which its paper treats as an oracle. Its swap to host memory frees nothing on unified memory,
so it discards the state instead. As a further baseline, we pause all sessions while the foreground
renders. \S\ref{sec:eval:valuation} adds variants of \name and three controls
that share its placement. \name's bound $B$ (\S\ref{sec:design:worth}) is
6\,s on the two PCs.

\noindent\textbf{Memory and storage.}
Every policy may hold at most 300\,MiB of memory, out of the 588\,MiB that the
six sessions' states take together (315 of 621\,MiB on the AMD PC). This budget represents what a phone or a
16\,GB laptop leaves the model's sessions once the foreground application and
the model's weights are resident; on the Mac Studio's 64\,GB, memory would
seldom run short. \name and the tiered LRU also get the same storage, 150 or 300\,MiB. Neither is enough to hold every
state: the first takes about half of what memory cannot hold, the second nearly
all. \name, its variant confined to the GPU
(\S\ref{sec:eval:valuation}), and the tiered LRU also run with 1\,GiB of
storage, which holds every state. Each result is the mean over four runs on the Mac Studio and three on the AMD
PC, which differ in their randomly drawn waits and foreground schedule.

\vspace{-0.5em}
\subsection{Retention under Equal Memory}
\label{sec:eval:choice}
\vspace{-0.3em}

\begin{figure*}[t]
  \centering
  \includegraphics[width=5.55in]{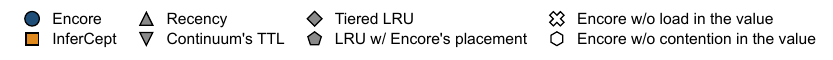}\\[1pt]
  \begin{subfigure}[t]{2.25in}
    \centering
    \includegraphics[width=2.25in]{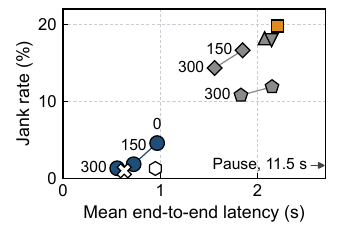}
    \caption{Mac Studio}
    \label{fig:tradeoff:mac}
  \end{subfigure}\hfill
  \begin{subfigure}[t]{2.25in}
    \centering
    \includegraphics[width=2.25in]{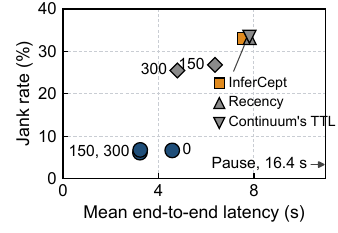}
    \caption{AMD PC}
    \label{fig:tradeoff:amd}
  \end{subfigure}\hfill
  \begin{subfigure}[t]{2.25in}
    \centering
    \includegraphics[width=2.25in]{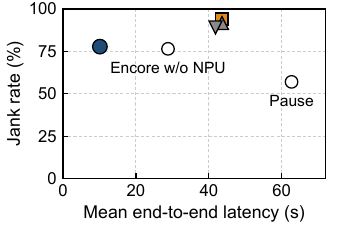}
    \caption{Galaxy S25}
    \label{fig:tradeoff:s25}
  \end{subfigure}
  \vspace{-0.5em}
  \caption{Mean end-to-end latency and jank rate of each policy on the
  six-session trace, with the same state memory for every policy (means of four
  runs on the Mac Studio, three on the AMD PC, and five on the Galaxy S25).
  Numbers next to points give the storage in MiB; unlabeled points had none. The
  Mac Studio's panel adds the controls of \S\ref{sec:eval:valuation}, which run
  with \name's placement; the two with another value are shown with 300\,MiB.
  Arrows give the latency of pausing the sessions where it lies beyond the
  plotted range. On the Galaxy S25 the TTL is a fixed 30\,s.}
  \label{fig:tradeoff}
  \vspace{-1.0em}
\end{figure*}

\begin{table}[t]
\centering
\footnotesize
\setlength{\tabcolsep}{4pt}
\begin{tabular}{@{}llrrr@{}}
\toprule
Storage & Policy & Mean (s) & p95 (s) & Jank (\%) \\
\midrule
None & \name & 0.97 & 2.78 & 4.6 \\
 & InferCept & 2.21 & 4.26 & 19.8 \\
 & Recency & 2.07 & 4.04 & 18.2 \\
 & Continuum's TTL & 2.15 & 4.07 & 17.9 \\
 & Pause & 11.51 & 44.70 & 1.7 \\
\addlinespace
150\,MiB & \name & 0.73 & 1.74 & 1.9 \\
 & Tiered LRU & 1.85 & 3.65 & 16.6 \\
\addlinespace
300\,MiB & \name & 0.56 & 1.59 & 1.3 \\
 & Tiered LRU & 1.56 & 3.02 & 14.3 \\
\addlinespace
1\,GiB & \name & 0.33 & 0.58 & 0.6 \\
 & Tiered LRU & 0.29 & 0.49 & 4.8 \\
\bottomrule
\end{tabular}
\caption{Six sessions with equal memory on the Mac Studio, by the storage each
policy is given; means over four runs. \emph{Mean}, \emph{p95}: mean and
95th-percentile end-to-end latency. \emph{Jank}: the foreground's jank rate.
\emph{Pause} runs no request while the foreground renders. With 1\,GiB, storage
holds every state.}
\label{tab:choice}
  \vspace{-1.0em}
\end{table}

\name resumes waiting sessions 2.1--2.8$\times$ faster than every retention
policy, with a lower 95th-percentile latency, whenever memory and storage cannot
hold every state (Figure~\ref{fig:tradeoff:mac} and Table~\ref{tab:choice}).
Its jank rate is about a quarter of each baseline's without storage and about a
tenth of the tiered LRU's with storage. Pausing the sessions while the
foreground renders keeps the jank rate at 1.7\%, but at 12$\times$ \name's mean
latency.

\begin{figure*}[t]
  \centering
  \includegraphics[width=7in]{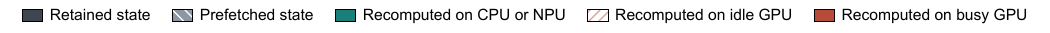}\\[2pt]
  \begin{subfigure}[t]{2.83in}
    \centering
    \includegraphics[width=2.83in]{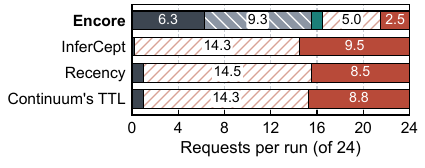}
    \caption{Mac Studio}
    \label{fig:requests:mac}
  \end{subfigure}\hfill
  \begin{subfigure}[t]{2.07in}
    \centering
    \includegraphics[width=2.07in]{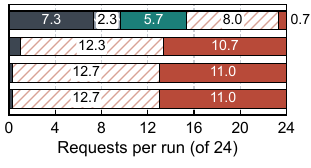}
    \caption{AMD PC}
    \label{fig:requests:amd}
  \end{subfigure}\hfill
  \begin{subfigure}[t]{2.07in}
    \centering
    \includegraphics[width=2.07in]{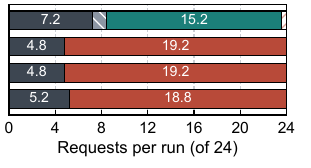}
    \caption{Galaxy S25}
    \label{fig:requests:s25}
  \end{subfigure}
  \vspace{-0.5em}
  \caption{How each of a run's 24 requests obtains its state without storage
  (means over four runs on the Mac Studio, three on the AMD PC, and five on the
  Galaxy S25).}
  \label{fig:requests}
  \vspace{-1.0em}
\end{figure*}

\begin{figure*}[t]
  \centering
  \includegraphics[width=7in]{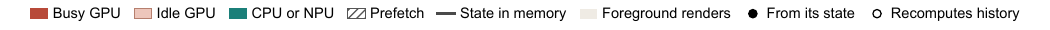}\\[1pt]
  \begin{subfigure}[t]{7in}
    \centering
    \includegraphics[width=7in]{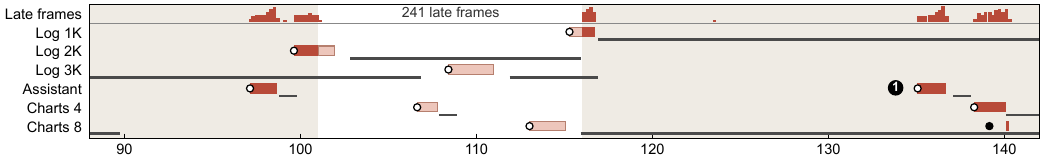}
    \caption{InferCept: 1 of the run's 24 requests continues from its state}
    \label{fig:timeline:infercept}
  \end{subfigure}\\[2pt]
  \begin{subfigure}[t]{7in}
    \centering
    \includegraphics[width=7in]{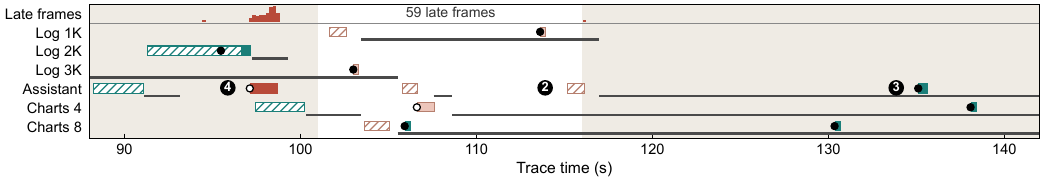}
    \caption{\name: 14 of the run's 24 requests continue from their states}
    \label{fig:timeline:fusion}
  \end{subfigure}
  \vspace{-0.5em}
  \caption{The same 54\,s of one run of the six-session trace on the Mac Studio
  without storage, under InferCept and under \name. Lines show when a session's
  state is in memory, blocks when its work runs, colored by processor, and
  circles the arrival of its requests; the top row counts the foreground's late
  frames. \callout{1}~A recomputation on the busy GPU. \callout{2}~A prefetch on
  the idle GPU. \callout{3}~The request of \callout{1}, continuing from its
  state on the CPU. \callout{4}~A request without a state while another session
  occupies the CPU and the NPU.}
  \label{fig:timeline}
  \vspace{-1.0em}
\end{figure*}

Without storage, the policies differ in which states they hold when sessions
return (Figure~\ref{fig:requests:mac}). A baseline has room for about three of
the six states, yet at most one of the 24 requests in a run finds its state in
memory: recency evicts the least recently used state, which among sessions that
take turns tends to be the next to return, and InferCept, though told every
wait in advance, discards nearly every state, because by its measure holding
one through such a wait costs more than recomputing it. Every other request
recomputes its history on the GPU, about nine a run while the foreground
renders. \name continues 15.5 of the 24 requests from a state, 6.25 from states
it retained and 9.25 from states it prefetched while their sessions still
waited. In Figure~\ref{fig:timeline}, the assistant's request takes 1.60\,s on
the busy GPU under InferCept~(\callout{1}) and makes all 44 frames rendered in
that time late; under \name it continues from a prefetched
state~(\callout{2}) on the CPU~(\callout{3}) in 0.52\,s, and no frame is late.
On average 2.5 of \name's requests still recompute on the GPU while the
foreground renders, ten in total over the four runs. Eight of the ten arrived
while another session's request or a prefetch occupied the CPU, which the NPU
backend needs as well, and \name predicted that waiting for the CPU would take
longer than starting on the GPU (\S\ref{sec:design:run}); \callout{4} is one of
them. The other two started on an idle GPU, and the foreground began to render
0.5 and 1.4\,s later.

With 150 or 300\,MiB of storage the gap remains. The six sessions' states take
588\,MiB at the start of a run and 620\,MiB by its end, and a state goes whole
into memory or into storage, so 300\,MiB of each cannot hold all six: the most
even split needs 302\,MiB on one side. The tiered LRU evicts from storage by
recency as it does from memory. With 300\,MiB, 65 of its 96 requests over the
four runs found that storage had already evicted their state, and it continued
27 from a state, 7 in memory and 20 swapped in. \name chooses what memory and
storage hold by the same value (\S\ref{sec:design:worth}) and prefetches ahead
of the return: it continues 18.5 of the 24 requests from a state with 150\,MiB
and 21.5 with 300\,MiB, against 3.8 and 6.8 under the tiered LRU.

\vspace{-0.5em}
\subsection{Sources of the Gain}
\label{sec:eval:valuation}
\vspace{-0.3em}

\begin{figure}[t]
  \centering
  \begin{subfigure}[t]{2.25in}
    \centering
    \includegraphics[width=2.25in]{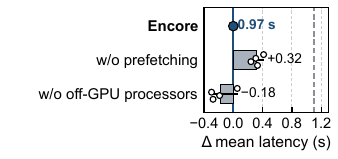}
    \caption{Latency, no storage}
    \label{fig:ablation:latency}
  \end{subfigure}\hfill
  \begin{subfigure}[t]{1.05in}
    \centering
    \includegraphics[width=1.05in]{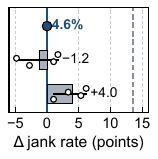}
    \caption{Jank, no storage}
    \label{fig:ablation:jank}
  \end{subfigure}\\[2pt]
  \begin{subfigure}[t]{2.25in}
    \centering
    \includegraphics[width=2.25in]{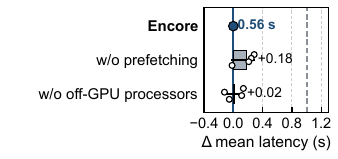}
    \caption{Latency, 300\,MiB}
    \label{fig:ablation:latency300}
  \end{subfigure}\hfill
  \begin{subfigure}[t]{1.05in}
    \centering
    \includegraphics[width=1.05in]{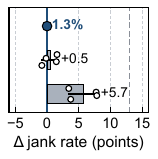}
    \caption{Jank, 300\,MiB}
    \label{fig:ablation:jank300}
  \end{subfigure}
  \vspace{-0.5em}
  \caption{\name with one mechanism removed, on the Mac Studio's six-session
  trace. $\Delta$ is the variant's mean latency or jank rate minus \name's in
  the same run, so a bar to the right of zero is worse than \name. Bars give the
  mean over the four runs and circles the single runs; the number at zero is
  \name's own mean. The dashed line is the baseline's $\Delta$: recency without
  storage, the tiered LRU with 300\,MiB.}
  \label{fig:ablation}
  \vspace{-1.0em}
\end{figure}

\name differs from the baselines in three ways: it places requests on every
backend, it prefetches, and it values states by the time and the contention they
save. This section separates the three, with controls that share \name's
placement (Figure~\ref{fig:tradeoff:mac}) and with ablations of \name
(Figure~\ref{fig:ablation}).

\noindent\textbf{LRU with \name's placement.}
The first control gives the LRU baselines \name's placement and nothing else. It
retains as recency does without storage and as the tiered LRU does with it, and
it prefetches nothing. Its jank rate is lower than the same policy's on the GPU
alone: 11.9\% against 18.2\% without storage, and 10.8\% against 14.3\% with
300\,MiB. Its mean latency is not: 2.15\,s against 2.07\,s, and 1.83\,s against
1.56\,s. Only 3 of its 24 requests continue from a state without storage, and 9
with 300\,MiB. For the others, placement can only choose where the history is
recomputed: on the GPU that the foreground holds, or on a processor several
times slower.

\noindent\textbf{State availability at arrival.}
\name w/o off-GPU processors is confined to the GPU, as the baselines are, so
it differs from them only in the states it holds. Without storage, 13.5 of its
24 requests continue from a retained or prefetched state. Its mean latency is
2.6--2.8$\times$ lower than the three baselines', and its jank rate is half
theirs. Prefetching supplies part of these states. Without it, \name's mean
latency is a third higher, though still 1.6--1.7$\times$ lower than the
baselines', and its jank rate is 3.4\%, against 4.6\% with prefetching.

\noindent\textbf{Effect of off-GPU placement.}
A request that continues from its state is short enough to run on the CPU or
NPU backend. Without the state, it would have to recompute the history there,
which on the Mac Studio's CPU takes ten times as long
(Figure~\ref{fig:paths}). Moving such requests off the GPU is what separates
\name from \name w/o off-GPU processors. It lowers the jank rate from 8.6\% to
4.6\% without storage and from 7.0\% to 1.3\% with 300\,MiB
(Figure~\ref{fig:ablation}), and it raises the mean latency from 0.79\,s to
0.97\,s without storage.

\begin{figure}[t]
  \centering
  \includegraphics[width=3.33in]{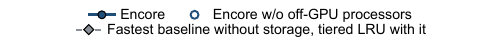}\\[1pt]
  \begin{subfigure}[t]{1.64in}
    \centering
    \includegraphics[width=1.64in]{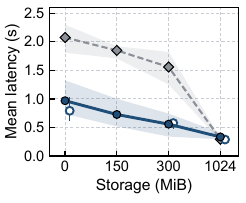}
    \caption{Mac Studio, latency}
    \label{fig:storage:latency}
  \end{subfigure}\hfill
  \begin{subfigure}[t]{1.64in}
    \centering
    \includegraphics[width=1.64in]{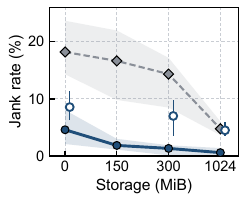}
    \caption{Mac Studio, jank}
    \label{fig:storage:jank}
  \end{subfigure}\\[2pt]
  \begin{subfigure}[t]{1.64in}
    \centering
    \includegraphics[width=1.64in]{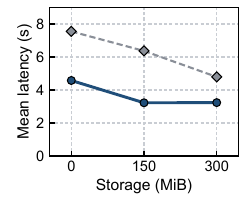}
    \caption{AMD PC, latency}
    \label{fig:storage:amd:latency}
  \end{subfigure}\hfill
  \begin{subfigure}[t]{1.64in}
    \centering
    \includegraphics[width=1.64in]{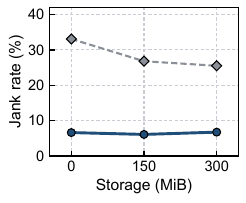}
    \caption{AMD PC, jank}
    \label{fig:storage:amd:jank}
  \end{subfigure}
  \vspace{-0.5em}
  \caption{The six-session trace by storage budget on the Mac Studio (M4 Max)
  and the AMD PC (Ryzen AI Max+ 388); 1\,GiB holds every state. Bands and lines
  span the Mac Studio's four runs. The AMD PC's points are means of three runs,
  in each of which \name is the faster at every budget.}
  \label{fig:storage}
  \vspace{-1.0em}
\end{figure}

\noindent\textbf{Storage that holds every state.}
With 1\,GiB of storage, every request continues from a state under all three
policies, and the mean latencies of \name and the tiered LRU are within
0.04\,s of each other (Figure~\ref{fig:storage}). \name is the slower, because
a third of its requests run off the GPU. The jank rates stay apart: 0.6\% under
\name, 4.8\% under the tiered LRU, and 4.5\% under \name w/o off-GPU
processors. Over the four runs, 31 of \name's requests arrive while the
foreground renders, and \name places 29 of them on the CPU or NPU backend, where
6 of the 635 overlapping frames are late. Under the other two policies such
requests run on the GPU, and 81--87\% of the overlapping frames are late.

\begin{figure}[t]
  \centering
  \begin{subfigure}[t]{1.64in}
    \centering
    \includegraphics[width=1.64in]{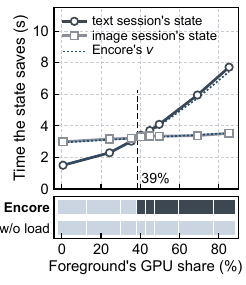}
    \caption{Time each state saves}
    \label{fig:load:value}
  \end{subfigure}\hfill
  \begin{subfigure}[t]{1.64in}
    \centering
    \includegraphics[width=1.64in]{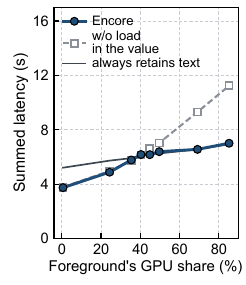}
    \caption{Latency of the two requests}
    \label{fig:load:latency}
  \end{subfigure}
  \vspace{-0.5em}
  \caption{Two sessions on the Mac Studio (M4 Max) with memory for one state,
  as the foreground's share of GPU time grows. (a)~What each state saves its
  session's next request (means and ranges of four runs), with \name's $v$
  dotted; the strip shows the state that \name and \name w/o load in the
  value retain, dark for the text session's. (b)~The two
  requests' latencies, summed.}
  \label{fig:load}
  \vspace{-1.0em}
\end{figure}

\noindent\textbf{The value under the same placement and prefetching.}
We compare \name with two variants that keep its backends, placement,
prefetching mechanism, and memory accounting, and differ only in how they value
a state. The first, \name w/o load in the value, values every state with the
costs of an idle device. The second, \name w/o contention in the value, knows
the load but sets $B = 0$ in the value, so a state is valued on its request's
fastest path whether or not that path contends with the foreground. Without
storage, the two variants' mean latencies are 1.16\,s and 1.01\,s, against
\name's 0.97\,s. With 300\,MiB of storage they are 0.63\,s and 0.95\,s, against
0.56\,s: counting contention in the value lowers the mean latency from 0.95\,s
to 0.56\,s at the same jank rate of 1.3\%. The effect of the value is thus
largest with 300\,MiB of storage.

\noindent\textbf{Retention as the load changes.}
Two sessions wait on the Mac Studio, one with a history of text and one with a
few images and a short text, and memory holds one of their states. We vary the
share of time the foreground holds the GPU over eight levels, from 0.6\% to 85\%. Two fixed policies, each always retaining one session's state,
give what each state saves: the latency of its session's next request under
the policy that evicts the state, minus the latency under the one that retains
it (Figure~\ref{fig:load}). The text session's state saves 1.5\,s on a nearly
idle device and 7.7\,s at 85\%, because recomputing it is almost all prefill,
the stage that slows the most off the GPU. The image session's state saves
3.0--3.5\,s at every level. The savings cross at 39\%. \name switches from the
image session's state to the text session's between the 35\% and 40\% levels,
and its $v$ stays within 0.3\,s of both savings.

Under \name the next requests of the two sessions together take 3.7\,s at the
lowest level and 7.0\,s at the highest, within 0.13\,s of the better fixed
policy throughout. \name w/o load in the value retains the image session's state at
every level; at 85\%
its two requests take 11.2\,s, 1.6$\times$ as long as under \name. The jank rate during the
requests is at most 2.1\% in all four configurations.

\begin{figure}[t]
  \centering
  \begin{subfigure}[t]{1.64in}
    \centering
    \includegraphics[width=1.64in]{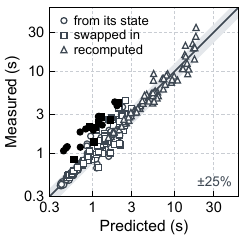}
    \caption{Mac Studio (M4 Max)}
    \label{fig:prediction:mac}
  \end{subfigure}\hfill
  \begin{subfigure}[t]{1.64in}
    \centering
    \includegraphics[width=1.64in]{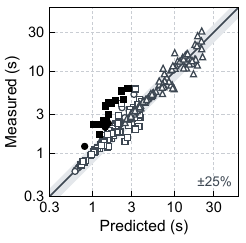}
    \caption{AMD Ryzen AI Max+ 388}
    \label{fig:prediction:amd}
  \end{subfigure}
  \vspace{-0.5em}
  \caption{The completion time \name predicted for each request when it
  arrived against the time measured, on logarithmic axes (288 requests on the
  Mac Studio, 216 on the AMD PC); the band is 25\% around the prediction. Filled
  marks are requests that waited for a backend behind work that arrived after
  the prediction was made.}
  \label{fig:prediction}
  \vspace{-1.0em}
\end{figure}

\noindent\textbf{Prediction accuracy.}
For 288 requests on the Mac Studio and 216 on the AMD PC,
Figure~\ref{fig:prediction} plots the measured completion time against the time
\name predicted when the request arrived. On each device the median error is
9\%, and 82\% of the requests fall within 25\% of the prediction; nearly half of
the rest waited behind work that arrived after the prediction was made (the
filled marks). The predicted return probabilities are calibrated to within
0.05, and 87\% of the states evicted in the expectation of a timely prefetch
were back in memory when their sessions returned. With the true waits and
foreground schedule in place of its predictions, \name's mean latency falls by
7\% and its jank rate by 0.6 points.

\vspace{-0.5em}
\subsection{AMD PC: A Shared Power Budget}
\label{sec:eval:amd}
\vspace{-0.3em}

The AMD PC's declaration (\S\ref{sec:design:predict}) lists the CPU backend as
contending with a foreground on the GPU (\S\ref{sec:motivation:demand}). The processor that spares such a foreground is the NPU,
even though part of the NPU backend's graph runs on the CPU. The value and the three decisions are the same as on the Mac Studio.

\noindent\textbf{Six sessions.}
On the trace of \S\ref{sec:eval:choice}, six states that take 621\,MiB on this
device share 315\,MiB of memory, and the baselines are recency, Continuum's TTL, and
InferCept's policy with its own estimate of each wait. \name's mean
end-to-end latency is 1.6--1.7$\times$ lower than theirs
(Figure~\ref{fig:tradeoff:amd}), and the jank rate falls to 6.6\%, against 33.1--33.4\%. With 150\,MiB of storage,
\name's mean latency is 2.0$\times$ lower than a tiered LRU's and its jank rate
is 6.1\% rather than 26.8\%; with 300\,MiB, 1.5$\times$ lower and 6.7\% rather
than 25.5\% (Figure~\ref{fig:storage}). Without storage, \name
continues 9.7 of the 24 requests in a run from a retained or prefetched state
(Figure~\ref{fig:requests:amd}), while no baseline exceeds 1.0, and only 0.7
of its requests recompute on the GPU while the foreground renders, compared with
10.7--11.0 for the baselines.

\noindent\textbf{The declared coupling.}
Without the declaration, \name treats the CPU as it does on the Mac. The
request of a returning session continues from its state on the CPU, and 22 or 23 of the foreground's frames miss their deadline while it runs, a jank rate of 16--18\%. With the declaration, the request runs on the NPU backend; in the two-session
experiment below, the two sessions' requests together make one or two of the foreground's frames late.

\noindent\textbf{Two sessions and memory for one state.}
A two-session experiment on this PC shows the same dependence on load. A state
saves its session 4--5$\times$ as much time under a foreground load as on an
idle device. With memory for one state, \name retains the state of the first
session to return when it values the state with times measured under the load,
and the two requests take 5.0--5.2\,s. With idle times it evicts that
state, and they take 8.4\,s. In four of six patterns of return, \name's total
is 1.6--2.3$\times$ lower than InferCept's.

\noindent\textbf{Stopping a prefetch.}
Because a prefetch stops at chunk boundaries (\S\ref{sec:design:prepare}), a
request that needs its backend waits only for the current chunk. On the CPU
backend with 128-token chunks, that wait is 1.0--1.6\,s, against 26--29\,s when
the recomputation runs to completion.

\noindent\textbf{Returning memory to the system.}
A system service must return memory when the operating system needs it. Four
sessions wait with 83--183\,MiB of state each, and another process allocates
3\,GiB when free memory is 266\,MiB short of that, with swap disabled. \name
reads the kernel's pressure-stall information and, 3--4\,s into the allocation,
evicts two states that together free the 266\,MiB; the process has its 3\,GiB
within 0.3\,s. With no state evicted, the same process stalls for 90\,s and
gives up short of its target. Once the pressure has subsided, \name prefetches
the two states while their sessions still wait, and all four sessions resume
from their states in 0.64--0.69\,s, as fast as when nothing was evicted. A
state swapped out to storage also returns its memory, and the session's next
request then completes within 0.2\,s of one from the retained state.

\vspace{-0.5em}
\subsection{Galaxy S25: A Phone under Sustained Load}
\label{sec:eval:s25}
\vspace{-0.3em}

On the Galaxy~S25 (Snapdragon 8 Elite) \name runs Qwen2.5-VL-3B with 4-bit
weights on the CPU, on the Adreno GPU through OpenCL, and on the Hexagon NPU.
We scale the six-session trace to the phone: the logs hold 0.5K--1.5K tokens,
the two chart sessions carry text in place of their images, memory holds about
half of the states, and there is no storage. The foreground is a 60\,fps GPU loop that fills half of each frame. The baselines are recency, InferCept's policy, and a
fixed 30\,s TTL, on the GPU as on the other devices. On the phone, pausing lets a running request finish. Every policy runs five times, each from a cool phone.

\noindent\textbf{Latency and paths.}
\name's mean latency is 10.1\,s, against 41.8--43.6\,s under the three
baselines (Figure~\ref{fig:tradeoff:s25}), and it is 3.3--5.3$\times$ lower in
each of the 15 paired runs. Under each baseline about 19 of the 24 requests in
a run recompute their history on the busy GPU (Figure~\ref{fig:requests:s25}).
Under \name none does: 8.4 continue from a retained or prefetched state, 15.2
recompute on the NPU, and 0.4 on the idle GPU. On an idle phone, recomputing a 1.8K-token state takes 1.9\,s on the NPU and 76\,s on the CPU.
Without the NPU backend (four runs), 15.8 of \name's requests recompute on the
busy GPU and its mean latency is 28.8\,s; enabling the NPU lowers it by
2.1--3.2$\times$ on the same four seeds. The baselines neither prefetch nor
leave the GPU, so these runs measure \name as a whole and do not separate what
its value contributes. Every request completed; 14 of \name's 120 and 5--7 of
each other policy's ended before their limit of 32 tokens, and we report the
times observed.

\noindent\textbf{The foreground.}
The foreground is not spared on this phone as it is on the other two devices.
Its jank rate is 77.8\% under \name, lower than under the three baselines in
every paired run (89.1--94.1\% on average). It is nearly the same without the
NPU backend (76.5\%), although with the NPU no request recomputes on the busy
GPU. A single recomputation on the NPU leaves
every frame on time, but in \name's runs the GPU's thermal cap engages about
20\,s into the trace and holds for 59\% of it, and on this phone a
long recomputation keeps the GPU throttled after it ends
(\S\ref{sec:motivation:demand}). These runs do not
isolate the cause. They do show that keeping recomputation off the foreground's
processor is not sufficient on a phone under sustained load: \name's
declaration of contention (\S\ref{sec:design:predict}) is static and does not take temperature into account.

\vspace{-0.6em}
\section{Related Work}
\label{sec:related}
\vspace{-0.4em}

Prior systems manage inference state, schedule inference, or, on machines
dedicated to inference, decide the two together. \name makes the state decision
on a device shared with other applications, where it changes which execution
paths a later request has.

\noindent\textbf{On-device LLM services.}
LLMS~\cite{yin2024llms} and its successor Libra~\cite{yin2026libra} run the
model as a system service and manage each application's context as memory
inside it: they compress KV chunks, swap them to storage, and evict those used
least recently and hardest to compress. mzCache~\cite{yu2026mzcache} evicts weights and
KV when Android asks for memory, then lets the CPU restore them while the GPU
starts on the layers still in memory. NPUGen~\cite{wang2026npugen} brings a long context's evicted KV back
by recomputing it on the NPU, idle while the CPU or GPU decodes, instead of
reading it from flash. It does so ahead of use and for that one context's
latency, and it throttles the recomputation when its own decoding slows. None of these systems chooses which of several sessions keep
their states by where the cost of bringing one back will fall: on which
processor, and whether the foreground application is using it.

\noindent\textbf{KV cache retention for agentic serving.}
InferCept~\cite{abhyankar2024infercept} weighs the GPU memory a paused
request's KV would waste against the time to recompute it,
Continuum~\cite{li2026continnum} sets a time-to-live from the tool's past
durations, and KVFlow~\cite{pan2025kvflow} evicts the agents whose next step
lies furthest ahead; others decide by GPU-seconds under the current load, a
state's position in the history, or a learned reuse
probability~\cite{choi2026adaptivekv,fan2026rethinkingeviction,liu2026kvlearn}.
Hibana~\cite{emara2026hibana} writes evicted sessions to SSD and reads them
back on the next turn, TripleKV~\cite{jaiswal2026triplekv} times that read to
the tool's predicted return, and PARK~\cite{miao2026park} prices retention
together with the routing of each turn across a cluster's endpoints. All of
these systems serve inference alone: in choosing which states to retain, they
do not weigh what other applications need from the same processors. On a
personal device those needs decide what losing a state costs, because
recomputing it either takes a processor another application is using or moves
to one several times slower. \name's value of a state includes the contention with the
foreground that the state avoids.

\noindent\textbf{Interference with foreground applications.}
Sereno~\cite{xin2026sereno} limits the memory bandwidth of NPU inference, and
EdgePace~\cite{mei2026edgepace} suspends prefill and decode at sublayer
boundaries; they cut the foreground's jank rate by up to 92.6\% and its deadline
misses by up to 96.1\%. Such regulators take the computation a request needs as
given and control how it runs. \name acts earlier, on how much computation the
request will need, by deciding whether its session's state is retained. A recomputation that \name cannot avoid can still run under such a regulator. On the Mac Studio and the AMD PC the NPU backends
left the jank rate of a foreground on the GPU under 1\%
(Figure~\ref{fig:coupling}, \S\ref{sec:eval:setup}). On the Galaxy~S25, where keeping
recomputation off the GPU was not enough (\S\ref{sec:eval:s25}), a regulator
such as Sereno's would complement \name.

\noindent\textbf{Heterogeneous on-device inference.}
Inference engines such as llm.npu~\cite{xu2025llmnpu},
HeteroInfer~\cite{chen2025heteroinfer}, NanoMind~\cite{li2026nanomind} and
CrossInfer~\cite{li2026crossinfer} divide one model's computation among a
device's CPU, GPU and NPU. These engines decide where a request's computation
runs. \name decides which states the request finds when it arrives, and so how
much computation there is to place. \name is built
on one of them, CrossInfer, and can restore a state computed on one backend by
importing it into another.

\noindent\textbf{Rematerialization and agent memory.}
Training systems trade memory for recomputation within one graph on one
GPU~\cite{jain2020checkmate,peng2020capuchin,kirisame2021dtr}; \name makes that
trade across independent sessions, where the recomputation lands on processors
other programs need. Agent frameworks such as MemGPT~\cite{packer2023memgpt},
Mem0~\cite{chhikara2025mem0} and AIOS~\cite{mei2025aios} manage the text a
model reads and when its calls run. The inference state computed from that text
lies outside their reach, in the model service, where \name manages it.
 
\vspace{-0.6em}
\section{Conclusion}
\label{sec:conclusion}
\vspace{-0.4em}
\name shows that the inference state of a shared on-device model shapes future
execution: it determines which stages a session's next request must run and on
which processors, so a decision about it can cost another application long
after the request that caused it. \name values each state by the time it saves
and the contention with the foreground it avoids under the device's load, and
uses that value to retain and prefetch states and to
place requests. On a Mac Studio and an AMD Ryzen AI PC it
resumes waiting sessions faster than existing retention policies while sparing
the foreground. On a Galaxy~S25 it resumes them several times faster, but
keeping recomputation off the GPU does not by itself protect the phone's
foreground under sustained load. As operating systems make one model a capability of every
application, its inference state belongs among the resources the system
schedules.

\bibliographystyle{plain}

\end{document}